\documentclass[pre,aps,preprint,11pt,amsmath,amssymb,longbibliography,superscriptaddress,groupedaddress,floatfix]{revtex4-2}

\usepackage[pdftex]{graphicx}       
\graphicspath{{figs/}}
\usepackage{txfonts}        
\usepackage{mathrsfs}	
\usepackage{orcidlink}	
\usepackage{layout}
\usepackage{enumitem}
\usepackage{multirow}
\setlist{nolistsep}

\usepackage{hyperref} 
\hypersetup{colorlinks,citecolor=blue,filecolor=blue,linkcolor=blue,urlcolor=blue}

\newcommand{\eref}[1]{Eq.~\eqref{#1}}
\newcommand{\fref}[1]{Fig.~\ref{#1}}
\newcommand{\sref}[1]{Section \ref{#1}}

\newcommand{\rr}{{\mathbf r}}

\newcommand\dg\dagger

\DeclareMathOperator{\var}{var }

\newcommand{\avgL}{{L}}
\newcommand{\avgRunconf}{R_\mathrm{u}}
\newcommand{\avgRsqueezed}{R_\mathrm{s}}

\newcommand{\nusqueezed}{{\nu_\mathrm{s}}}
\newcommand{\nuunconf}{{\nu_\mathrm{u}}}
\newcommand{\nudim}[1]{{\nu_{#1}}}

\newcommand{\affilSwinburne}{Department of Mathematics, Swinburne University of Technology, Hawthorn, VIC 3122, Australia}
\newcommand{\affilUniMelb}{School of Mathematics and Statistics, University of Melbourne, Victoria 3010, Australia}

\begin{document}

\title{Squeezed self-avoiding walks in boxes and tubes}

\author{C J Bradly\orcidlink{0000-0002-5413-777X}}
	\affiliation{\affilSwinburne}
	\email{cbradly@swin.edu.au}
\author{A L Owczarek\orcidlink{0000-0001-8919-3424}}
	\affiliation{\affilUniMelb}
	

\begin{abstract}
	The manipulation of long-chain molecules is an important technique in many processes in biophysics.
	As the ability to manipulate long-chain molecules grows more sophisticated so does the need to analyse accompanying models.
	We investigate a lattice polymer model called a self-avoiding walk that is subject to a force from multiple directions, representing squeezing or compression in a box or between parallel walls.
	This extends previous studies that pull walks at a single end or interior point, or compress them between two surfaces.
	We present scaling arguments for critical properties and use Monte Carlo simulations to estimate the critical exponents.
	We find previously unknown scaling exponents for the configurational properties of the walks when the force is directed inwards.
	For walks squeezed on all sides we find that the length scaling of the average bounding box size $\avgL$ has exponent $\nusqueezed = 0.581(1)$ for $d = 2$ and $\nusqueezed = 0.4480(3)$ for $d = 3$, and for walks squeezed in a tube on the simple cubic lattice we find $\nusqueezed = 0.3850(5)$.
	In particular, these exponents differ from the scaling of the same models in the infinite force limit.
	For example, when the walks are squeezed between two parallel walls this limit represents reducing the dimension of the lattice and when the walks are squeezed from all sides this limit represents dense walks in a box.
	The squeezed phase is distinct from these cases and indicates novel behaviour.
\end{abstract}

\maketitle


\section{Introduction}
\label{sec:Intro}

The response of polymers when subject to a force is of great interest in statistical mechanics. 
Study of biopolymers often involves some form of confinement, such as translocation through pores and nanotubes \cite{Slonkina2003,Sotta2000}.
In complex fluids polymers can be adsorbed to colloidal particles in scenarios like steric stabilization where there is an effective interaction between colloids \cite{Verma1998} or with a wall \cite{Milchev2002}.
The adsorbed polymers can be modeled as confined to an infinite slab and subject to compressive forces. 
Similarly, the bulk properties of polymer gels and rubbers depend on understanding the properties of single subchains in a polymer network subject to stresses \cite{Shirai2023}.
More directly, the development of atomic force microscopy and optical and magnetic tweezer methods have enabled the manipulation and confinement of individual polymers \cite{Neuman2008} and thus the study of how a polymer escapes out from under the compression of an atomic force microscopy tip \cite{Guffond1997}. 

In statistical mechanics the self-avoiding walk (SAW) is the canonical model for understanding the configurational properties of long polymer molecules \cite{Madras1993,Rensburg2015} and possesses the same scaling properties as real polymers \cite{DeGennes1979,Edwards1965}. 
The key quantities of interest for relating SAWs to physical polymers are metric quantities such as the end-to-end distance $R$, which scales with the number $n$ of steps, or monomers, as  $R \sim B \, n^\nu$ where $B$ is a non-universal amplitude and $\nu$ is the Flory metric exponent governing the size of the polymer.
The Flory exponent $\nu$ also governs other metric quantities such as radius of gyration.
The exponent $\nu$ is universal, meaning its value does not depend on the specific lattice, e.g.~square vs.~honeycomb, but on the dimension of the lattice.
Here we are interested in metric exponents when the SAWs are subject to geometric constraints that confine them, and particularly when the degree of constraint is parametrised, representing the application of a force.

There are some common features to almost all models of lattice polymers subject to a force, which can be illustrated by one of the simplest models of applying a force, that of a SAW with one end tethered to an impermeable surface, and a force applied perpendicular to this surface acting on the untethered endpoint of the walk.
This model reflects the ability in experiments to manipulate individual polymers using atomic force microscopy \cite{Bemis1999,Grebikova2018}.
If the force is directed away from the tethering surface then the walk is `stretched' or the size of the walk is `ballistic' meaning (in the limit of large $n$) $R \sim n$ (also denoted by $\nu = 1$) \cite{Ioffe2010}.
We adopt the convention that the magnitude of the force is negative, $F < 0$.
On the other hand if the force is directed towards the surface ($F > 0$) the untethered endpoint is very likely to be found in the surface; in this pushed phase the force acts locally, pushing the endpoint towards the surface while the bulk of the walk is free to explore the half-space (albeit not in the same way as free SAWs where the untethered endpoint is completely unrestrained).
Such configurations are called self-avoiding loops and have been studied in their own right in relation to self-avoiding polygons \cite{Guttmann2018}.
There is a critical point between these phases, proved to be at the obvious point of zero force \cite{Beaton2015,Madras2017}, and it is known that this transition is second order \cite{Bradly2023}.
The ballistic scaling in the $F < 0$ phase and the continuous transition at $F = 0$ are the features common to all variations of SAWs subject to a force.

Other studies have considered variation on the application of a force acting at a single point of the walk in a single direction, including at different parts along the SAW \cite{Rensburg2016b,Rensburg2017,Bradly2019d} or at different angles to the surface \cite{Osborn2010,Orlandini2010,Bradly2026}, or to nonlinear walks like stars \cite{Rensburg2018,Bradly2019c}.
These models have more complicated phase diagrams because they are also including the effect of an interaction with the impermeable surface but where the surface interaction is not significant there is a ballistic phase and a transition at zero force.

Recently, there has been interest in how the choice of statistical ensemble affects the behaviour of polymers subject to a force applied at the untethered endpoint \cite{Giordano2018} including experimentally \cite{Andersen2025}.
The isotensional ensemble, which we use in this paper, considers the force $F$ to be exact and the average response $\avgL = \langle l \rangle$ to be determined.
Alternatively, in the isometric ensemble the position of the endpoint is fixed and the average force $\langle F \rangle$ is determined.
In the thermodynamic limit of long lengths the two ensembles coincide, that is, the relation between applied force and endpoint position can be obtained from either ensemble. 
Recently, a difference in these two ensembles was proposed in the case of block copolymers using an underlying simple random walk model \cite{Polotsky2026}. 
However, for SAWs there are usually no exact solutions so we cannot resolve any difference between these two ensembles at long lengths.

The application of a global force is related to SAWs with finite geometric confinement, which introduces a new length scale $l$, typically aligned with the lattice.
For example, walks in a strip of width $l$ or a box of side length $l$.
Geometric confinement of walks also includes semi-infinite geometric constraints, i.e. walks in a half-space or walks in a wedge \cite{Hammersley1985, Duplantier1986c,Deutscher2008}. 
There are other cases where the geometric restriction is finite in some dimensions and semi-infinite in another, e.g. a finite-depth pore or a finite-width anvil and hammer. 
In these systems the interesting phenomenon is the escape transition where the the abrupt end of the finite geometric constriction corresponds to a change in entropy of the walks \cite{Rensburg2023,Bradly2024}.
These are interesting problems in themselves but these cases do not allow the force to be applied via geometric constraint (e.g. the earlier example of one end tethered to a surface and force applied to the other end) and so here we are interested only in confinement with at least one finite dimension.
The confinement can be in any number of dimensions (at most the dimension of the lattice) giving rise to walks in slits, slabs \cite{Guttmann1978,Rensburg2005,Rensburg2006}, tubes \cite{Benito2018} etc.
If $l$ is fixed, then we can ask how does the metric size $R$ scale with walk length $n$, especially as $R \to l$; this has been studied before as the problem of walks crossing a square \cite{Whittington1990, Madras1995,Guttmann2022,Beaton2023} or growing within a fixed box \cite{Bradly2022a}.
The same question can be applied to related models especially self-avoiding polygons \cite{Whittington2023}.

In this paper we combine the effect of a confining geometry with an applied force on the conformational properties of SAWs.
In \sref{sec:Model} we define the SAW models and how the force is applied to their geometric constraints.
We have previously considered walks squeezed between two parallel walls, and this model is generalised to walks squeezed on all sides by a box or, in the case of walks on the simple cubic lattice, walks squeezed in a tube.
We discuss expected scaling behaviour, especially when the force is large.
In \sref{sec:Simulations}, we describe the Monte Carlo method used to sample SAWs and in \sref{sec:Results} we present numerical estimates of the scaling exponents, as well as thermodynamic quantities and critical exponents.
For finite squeezing force, we propose that for all models there is a `squeezed' phase that displays novel scaling unlike the dense or reduced-dimensionality cases corresponding to infinite force and unlike the critical transition at zero force or the ballistic/stretched phase.
While we have seen this in our previous work where the walks are squeezed between two parallel walls \cite{Bradly2025}, for walks squeezed on all sides the exponents are new and have no obvious relation to known metric scaling exponents.

\section{Squeezed walks}
\label{sec:Model}

\begin{figure}[t!]
	\centering
	\includegraphics[width=\columnwidth]{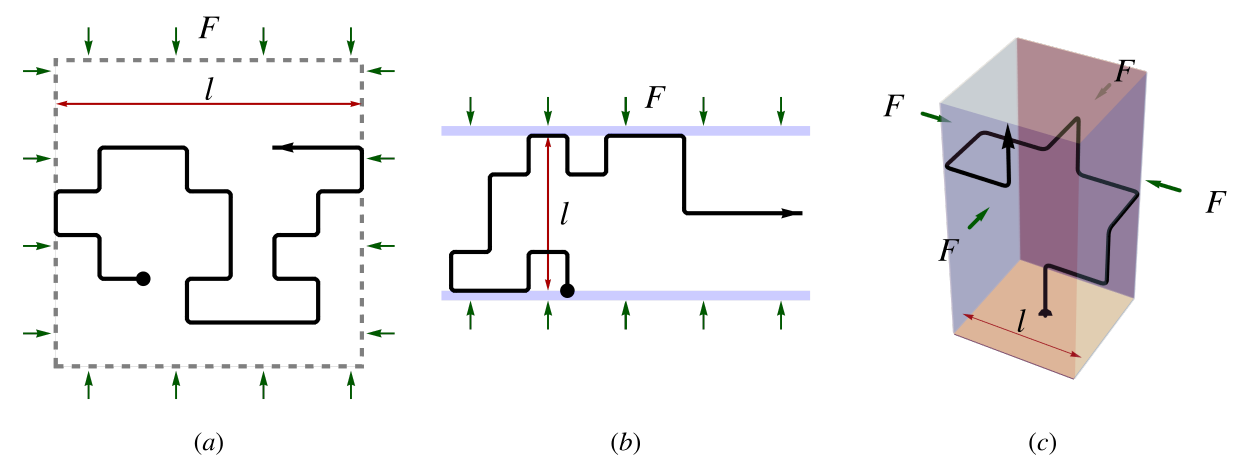}
    \label{fig:Model}
	\caption{Self-avoiding walk models subject to squeezing forces.
	(a) A SAW on the square lattice squeezed by a force $F$ from all directions, $(d,g) = (2,2)$.
	(b) A SAW on the square lattice squeezed between two parallel walls, $(d,g) = (2,1)$.
	(c) A SAW on the simple cubic lattice squeezed by a square-based tube, $(d,g) = (3,2)$.
	}
\end{figure}

The models we consider here can be described by similar notation.
Consider SAWs on the $d$-dimensional regular lattice $\mathbb{Z}_d$, with a geometric constraint applied in $g$ dimensions.
We call $g$ the degree of constraint and $0 \leq g \leq d$.
The length scale of the constraint is assumed to be isotropic in all $g$ dimensions, and is denoted $l$.
If $g = 0$ the walks are unconstrained, $g = 1$ means the walks are confined between two parallel $(d - 1)$-dimensional walls separated by $l$ and $g = d$ means the walks are confined to a box of side length $l$.
Where possible, $1 < g < d$ means a tube with cross-sectional side-length $l$.
In \fref{fig:Model} we show (a) SAWs on the square lattice confined on all sides by a box of side length $l$, (b) SAWs on the square lattice confined in one dimensions by parallel walls with separation $l$ and (c) for the 3D case, SAWs confined on two sides by a tube with cross-sectional side length $l$.
Note that the walks are always considered to be touching at least one pair of walls, so that a force of magnitude $F$ is applied to the walk.
Positive magnitude $F > 0$ is in the direction of squeezing the walks, inducing smaller constraint size $l$.

In order to calculate ensemble averages of metric or other quantities, we count the number of SAWs of length $n$ with (smallest) bounding box, slab or tube of size $l$, denoted $b^{(d,g)}_n(l)$, where $(d,g)$ indicates the dimension of the lattice and constraining force, respectively.
The following formulations apply to all models considered here and so we omit the superscript $(d,g)$ for clarity, except when a specific case is considered.
In the canonical ensemble we weight the walks with a Boltzmann weight conjugate to an applied force to give a partition function
\begin{equation}
    Z_n(F) = \sum_{l} b_n(l) \, y^l,
    \label{eq:PartitionSqueezed}
\end{equation}
where $y = \exp(-F / k_B T)$.
Subsequently, we have the free energy
\begin{equation}
    f(F) = \lim_{n \to \infty} f_n(F) = \lim_{n \to \infty} \frac{1}{n} \log Z_n(F),
    \label{eq:FreeEnergySqueezed}
\end{equation}
assuming the limit exists.

One of the basic questions in lattice polymers is determining the scaling of metric quantities such as the average end-to-end distance $R$, which for walks of length $n$ scales as $R^2 \sim A \, n^{2\nu}$, where $\nu$ is the metric or Flory exponent.
With the introduction of a force the size of the walk should be decomposed into the component in the $g$ squeezing dimensions and the component in the $d - g$ unconfined dimensions.
First, the metric quantity `parallel' to the force is simply the average size of the geometric confinement 
\begin{equation}
    \avgL = \langle l \rangle = \frac{\partial f_n(F)}{\partial F} = \frac{1}{Z_n(F)} \sum_{l} l \, b_n(l) \, y^l.
    \label{eq:OrderParameterL}
\end{equation}
For general squeezing force $F$ the average size $\avgL$ is the appropriate order parameter.
The signature of the phase transition at $F = 0$ can be identified by an increase in the variance
\begin{equation}
	\mathrm{var}(l) = \langle l^2 \rangle - \langle l \rangle^2.
	\label{eq:VarianceL}
\end{equation}
The component of $R$ orthogonal to the force we denote $\avgRunconf$ and it is the average end-to-end distance of the walk projected onto the $d - g$ dimensions in which the walk is unconfined.
For a walk whose $i^\text{th}$ step has coordinates $\rr_i = (x_{i,1},\ldots,x_{i,d} )$ we calculate
\begin{equation}
	R = \sqrt{\left\langle \rr_n^2 \right\rangle}, \quad \avgRsqueezed = \sqrt{\left\langle \sum_{k=1}^g x_{n,k}^2 \right\rangle}, \quad \avgRunconf = \sqrt{\left\langle \sum_{k=g+1}^d x_{n,k}^2 \right\rangle} \, .
\end{equation}
For example, for walks in a tube $\avgRunconf$ is the average end-to-end distance along the tube, while for walks squeezed in a box on all sides $\avgRunconf$ is not defined.
For completeness, for free walks $\avgRunconf = R$, whereas $\avgL$ is not defined.
For most cases we will only compare $\avgRunconf$ and $\avgL$, since $\avgRsqueezed \leq \avgL$ but with the same scaling, and $\avgL$ is a more natural order parameter.
The finite length scaling of $\avgL$ and $\avgRsqueezed$ is determined by $\nusqueezed$, the exponent for the squeezed dimensions and the finite length scaling of $\avgRunconf$ is determined by $\nuunconf$, the exponent for the unconfined dimensions.
Finally, for $g = d$ where SAWs are squeezed from all sides in a box, \fref{fig:Model}(a), it is also useful to consider the density 
\begin{equation}
	\rho = \frac{n}{\langle l^d \rangle},
	\label{eq:Density}
\end{equation}
where $d$ is the dimension of the lattice.

For all cases, and in the limit of long walk lengths, $n \to \infty$, when $y > 1$ ($F < 0$) there is a stretched phase so that $\avgL \approx n$, i.e.~ballistic scaling.
The component of the endpoint orthogonal to the force behaves as a small simple random walk, $\avgRunconf \sim O(n^{1/2})$.
The configuration is a straight rod in the limit $F \to -\infty$.
This phase may not be physically relevant because it models the polymer as attached to an expanding boundary but the attachment point is not fixed and can be any step along the walk and any point on the boundary.
However, we include it for completeness and because it has the usual ballistic scaling.
At $F = 0$, for all models, we expect a transition between this stretched phase ($F < 0$) and a squeezed (or compressed) phase ($F > 0$).
At this point the walk behaves as a free walk and so any metric quantity should scale with the usual Flory exponent $\nudim{d}$.

In the squeezed phase ($F > 0$) the average box size scales as $\avgL \sim C \, n^\nusqueezed$ where the exponent $\nusqueezed$ for the squeezed phase is generally unknown and may differ in each case depending on the way the force is applied.
We have previously \cite{Bradly2025} considered walks squeezed between two parallel walls, the $g = 1$ model, and found new scaling when $F > 0$, namely $\nusqueezed = \nudim{d} / (1+ \nudim{d})$ using SLE scaling arguments.
This resolves to $\nusqueezed = 3/7$ for $d = 2$ and $\nusqueezed \approx 0.370$ for $d = 3$, and Monte Carlo estimates are consistent with these values.
Note that the sign of the force $F$ is reversed in that work compared to the present work.
For walks squeezed on all sides by a box and for walks on the simple cubic lattice squeezed by a tube the value of $\nusqueezed$ has been estimated with Monte Carlo simulation.
Similarly, the metric scale orthogonal to the force has some scaling exponent $\nuunconf$ in the squeezed phase.
In summary, in the thermodynamic limit (long lengths $n$)
\begin{equation}
    \avgL \sim \begin{cases}
        A \, n & F < 0 \\
        B \, n^\nudim{d} & F = 0 \\
        C \, n^\nusqueezed & F > 0
    \end{cases},
	\qquad
	\avgRunconf \sim \begin{cases}
        D \, n^{1/2} & F < 0 \\
        E \, n^\nudim{d} & F = 0 \\
        F \, n^\nuunconf & F > 0
    \end{cases},
    \label{eq:AverageLAsymptotic}
\end{equation}
where all coefficients are non-universal constants.

The squeezed phase is different to the limit $F \to \infty$, which we identify as equivalent to changing the constraint.
For walks squeezed between two parallel walls ($g = 1$), the limit of infinite force is equivalent to the walks being confined to a $(d - 1)$-dimensional (hyper)plane, and so $\avgL = 0$ and the end-to-end distance adopts the scaling $\avgRunconf \sim n^{\nudim{d - 1}}$.
Similarly for SAWs on the simple cubic lattice confined to a tube, $(d,g) = (3,2)$, the $F \to \infty$ limit can be interpreted as the walks being confined to a line, in which case $\avgL = 0$ and $\avgRunconf = R \sim n$.
For walks confined to a square or cube ($g = d$), the limit $F \to \infty$ means that the walks become dense within their bounding box.
In the special case that $n = l^d$ we can identify this limit with Hamiltonian walks \cite{Knuth1976,BousquetMelou2005}.
The scaling in this limit would then be $\rho = 1$ (dense walks), $\avgL \sim n^{1/d}$ and $R \sim n^{1/d}$ (with $\avgL > R$) and $\avgRunconf$ undefined.
Naively one might expect to see these quasi-reduced dimensional scalings appear in the numerical data when the squeezing force is large, but this is not the case; the squeezed phase is distinct.

\section{Method}
\label{sec:Simulations}

To estimate the scaling exponents of squeezed SAWs we use Monte Carlo simulations, specifically the flatPERM algorithm \cite{Prellberg2004}.
Given a current sample of a SAW, the basic move of this algorithm is to attempt to extend the endpoint of the walk, choosing uniformly at random from the set of unoccupied neighbouring sites.
The number of possible extensions $a_i$ at each step is accumulated as a weight $W_{nl} = \prod_{i=0}^{n-1} a_i$ for an $n$-step walk that is subject to a geometric constraint of size $l$.
FlatPERM is designed so that the output histogram of accumulated weights approximates the number of walks; in this case $\langle W_{nl} \rangle \approx b_n(l)$. 
In order to reach this equilibrium, if the weight of the current sample is larger than the running average $\langle W_{nl} \rangle$ then the sample is \emph{enriched}, meaning the sample is duplicated and each copy is continued independently with reduced weight.
If the weight of the current sample is smaller than the running average then the sample is (probabilistically) \emph{pruned}, meaning the endpoint is repeatedly removed until the sample returns to an earlier state where enrichment occurred and another endpoint extension is chosen to continue.
A maximum size $n_\mathrm{max}$ is set and samples at that length are always pruned and if the sample is pruned all the way back to a single site then a new iteration is started.
In the original implementation of PERM \cite{Grassberger1997} the pruning and enrichment were controlled parametrically. FlatPERM is a flat histogram implementation where the choice to prune or enrich is parameter free; it depends on the ratio of the current weight to the running average.
Furthermore, we use a parallel implementation of flatPERM with multiple independent walkers accumulating statistics for a shared memory histogram $\langle W_{nl} \rangle$ \cite{Campbell2020}.
The parallel implementation greatly improves the initial approach to equilibration of the simulation.

An advantage of flatPERM is that the smallest bounding box size $l$ can be measured for each sample as a microcanonical parameter and thus is a second dimension of the histogram $\langle W_{nl} \rangle$.
In this setup a single simulation is performed to obtain samples of walks that touch their bounding box for all values $0 \leq n \leq n_\mathrm{max}$ and $0 \leq l \leq n$.
The algorithm is athermal meaning that $\langle W_{nl} \rangle$, the approximated values of $b_n(l)$, are combined with the Boltzmann weights $y$ after the simulation is performed to calculate thermodynamic quantities discussed in \sref{sec:Model}.
In practice, rather than constructing the free energy and differentiating it directly as in \eref{eq:OrderParameterL}, we also record histograms of higher moments, $ \langle l \, W_{nl} \rangle$ and $\langle l^2 W_{nl} \rangle$, for calculating $\avgL$ and $\mathrm{var}(l)$.

\section{Numerical results}
\label{sec:Results}

\begin{figure}[t!]
	\centering
	\includegraphics[width=\columnwidth]{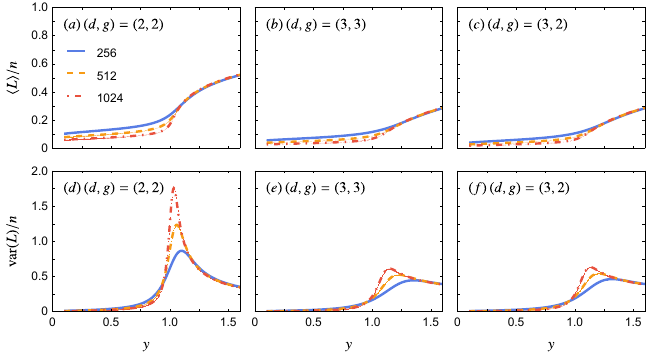}
	\caption{Thermodynamic properties of squeezed SAWs as a function of weight $y = \exp (-F)$.
	Top (a-c) the order parameter $\avgL / n$ and bottom (d-f) the variance $\mathrm{var}(l) / n$ for different lengths $n = 256,512,1024$.
	From left to right are: (a,d) square lattice, squeezed by a box on all sides, $(d,g) = (2,2)$; (b,e) simple cubic lattice, squeezed by a box on all sides, $(d,g) = (3,3)$; and (c,f) simple cubic lattice squeezed by a tube on two sides, $(d,g) = (3,2)$.
	}
	\label{fig:Thermo}
\end{figure}

\subsection{Thermodynamics and phases}

In \fref{fig:Thermo} we plot thermodynamic quantities for the three cases of walks with new data.
The quantities shown are (top) the order parameter $\avgL / n$ and (bottom) the variance in the length scale  $\mathrm{var}(l) / n$.
From left to right are walks on the square lattice with force applied to a bounding square, $(d,g) = (2,2)$, walks on the simple cubic lattice with force applied to a bounding cube, $(d,g) = (3,3)$, and walks on the simple cubic lattice with force applied to a bounding square tube, $(d,g) = (3,2)$.
Curves are shown for several length scales up to the maximum considered in the simulations, namely $n = 256, 512, 1024$, which indicates the expected behaviour as lengths become long.
All three cases have the following common properties.
In the squeezed phase ($y < 1$) the order parameter $\avgL / n$ is small and decreases as either $n$ increases or $y$ decreases.
In the stretched phase ($y > 1$) the order parameter increases smoothly as stretching force increases; a large force is required to stretch the walk taut, i.~e.~to obtain $\avgL / n \approx 1$.
That the curves already appear to lie on top of each other suggests that the scaling is ballistic (linear in $n$) as expected.
There is a phase transition at zero force ($y = 1$) indicated by the formation of a peak in the variance as $n$ increases, and it appears to be continuous given that the behaviour of the order parameter in this region.
A more precise characterisation of the transition requires estimating critical exponents, see below.

The stretched phase, where $y > 0$, shows standard behaviour for walks subject to a pulling force in that the average box size $\avgL / n$ increases with increasing force.
In the thermodynamic limit we expect this matches ballistic behaviour where a metric order parameter such as the bounding box size scales as $\avgL \sim n$.
Lastly, there is a transition between the stretched and squeezed phases at zero force, particularly evidenced by the emergence of a sharp peak in the variance, and the collapse of the order parameter curves onto a single continuous line.
Further details of the transition will be gained from the estimation of critical exponents.

\begin{figure}[t!]
	\centering
	\includegraphics[width=0.75\columnwidth]{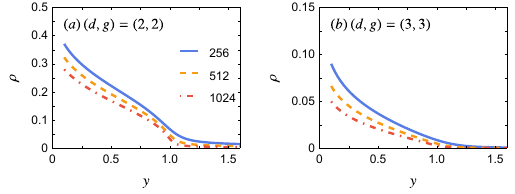}
	\caption{Density $\rho$ of SAWs squeezed by a box on all sides as a function of weight $y = \exp \, (-F)$ for different lengths $n = 256,512,1024$.
	From left to right are: (a) square lattice, $(d,g) = (2,2)$; and (b) simple cubic lattice, $(d,g) = (3,3)$.
	Error bars are within linewidth.
	}
	\label{fig:Density}
\end{figure}

For the cases where the walks are confined by a bounding box on all sides, $g = d$, the density of monomers within the bounding box is relevant.
The density is not relevant to other cases where there remains an infinite (or at least semi-infinite) dimension of the lattice.
In \fref{fig:Density} we plot the density $\rho$ for walks squeezed by a box on (a) the square lattice $d = g = 2$, and (b) the simple cubic lattice $d = g = 3$.
In the stretched phase $y > 1$ the density $\rho$ vanishes quickly.
In both cases the density $\rho$ increases sharply as $y$ decreases but decreases as $n$ increases.
Dense walks correspond to $\rho \to 1$, but the squeezed phase has clear finite values of density less than unity, i.e.~$0 < \rho < 1$.
However, in the parameter range considered here the density is still low and the walks are not dense.
If we identify $y = 0$ with truly dense walks then we would expect that $\rho(y = 0) = 1$ for walks squeezed on all sides, so the density is not really \emph{diverging} as it may appear from these plots.
The density of walks on the simple cubic lattice is even lower than for the square lattice.

\begin{figure}[t!]
	\centering
	\includegraphics[width=\columnwidth]{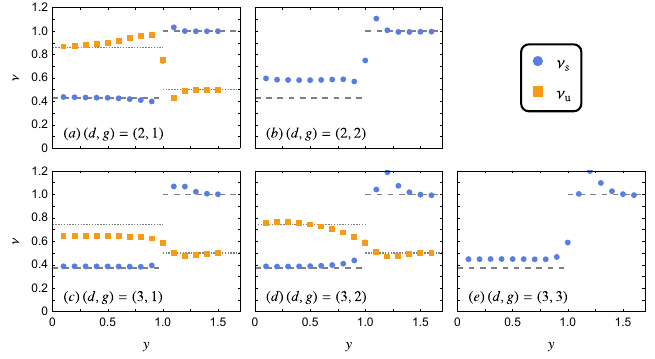}
	\caption{
		Leading order exponents $\nusqueezed$ and $\nuunconf$ for squeezed SAWs.
		For comparison the data from Ref.~\cite{Bradly2025} for walks squeezed between two walls $g = 1$ are shown for the (a) square and (b) simple cubic lattices.
		The new models considered here are SAWs squeezed by a box on all sides $g = d$ for the (b) square lattice and (e) simple cubic lattice. The quantity $\avgRunconf$ is not relevant for these cases.
		Finally, (d) walks on the simple cubic lattice squeezed by a tube on two sides, $(d,g) = (3,2)$.
		Also shown (gray dashed and dotted lines, respectively) are the values $\nusqueezed = 1$ and $\nuunconf = 1/2$ for the stretched or ballistic phase ($y > 1$) and the speculative values $\nusqueezed = \nudim{d} / (1 + \nudim{d})$ and $\nuunconf = 2\nudim{d} / (1 + \nudim{d})$ for the squeezed phase ($y < 1$).
	}
	\label{fig:OrderParameterScaling}
\end{figure}

\subsection{Scaling exponents}

To estimate the scaling exponent $\nusqueezed$ we model the order parameter $\avgL$ calculated from Monte Carlo simulations with the standard finite-size scaling ansatz
\begin{equation}
	\avgL = L_0 \, n^\nusqueezed \left( 1 + \frac{L_1}{n^\Delta} \right),
	\label{eq:OrderParameterFSS}
\end{equation}
where $L_0$ and $L_1$ are non-universal constants independent of $n$, and $\Delta$ is a correction to scaling exponent that is fixed to represent the effect of higher-order terms.
The value of $\Delta$ is assumed to be $1$ for the square lattice and $1/2$ for the simple cubic lattice.
Similarly, to estimate the scaling exponent $\nuunconf$ we model
\begin{equation}
	\avgRunconf^2 = R_0 \, n^{2\nuunconf} \left( 1 + \frac{R_1}{n^\Delta} \right),
	\label{eq:MetricFSS}
\end{equation}
and similar for $R$ where necessary.
To fits Monte Carlo data to these models, we first take the logarithm of both sides, noting that $\log(1+x) \approx x$ for small $x$.
Then least-squares regression is applied using data over the range $n = 256,\ldots,1024$.

In \fref{fig:OrderParameterScaling} we show estimates for $\nusqueezed$ and $\nuunconf$ for squeezed walks in $d = 2$ (top row) and $d = 3$ dimensions, with dimension of squeezing force $g$ increasing from left to right.
Specifically, the new models considered here are walks squeezed by (b) a box on the square lattice $(d,g) = (2,2)$, (e) a box on the simple cubic lattice $(d,g) = (3,3)$, and (d) a tube on the simple cubic lattice $(d,g) = (3,2)$.
For walks squeezed on all sides the quantity $\avgRunconf$ is the same as $R$ and so is omitted for these cases.
For comparison, (a) and (b) show estimates previously obtained in Ref.~\cite{Bradly2025} for $(d,g) = (2,1)$ and $(d,g) = (3,1)$, respectively.
Note that in that paper the exponent $\nuunconf$ was denoted $\nu_\parallel$, being the exponent associated with the component of $R$ parallel to the compressing walls.
Firstly, we show some values for $y > 1$ ($F < 0$) to indicate that in all cases the stretched phase is ballistic, $\nusqueezed = 1$, as indicated by the gray dashed line.
In this phase $\nuunconf = 1/2$ indicating that the position of the endpoint perpendicular to the applied force is a simple random walk.
At the transition point $y = 1$ ($F = 0$) the walks are free and both $\nusqueezed$ and $\nuunconf$ adopt the free walk value $\nudim{2} = 3/4$ \cite{Nienhuis1982} or $\nudim{3} = 0.587597\ldots$ \cite{Clisby2010}, depending on the dimension of the lattice.

In the squeezed phase $y < 1$ the exponents adopt new values that are independent of $y$ (away from the critical region).
Our main result is the new values of exponents for walks squeezed in a box, i.e.~$g = d$.
For $d = g$, the new exponents are $\nusqueezed = 0.581(1)$ for $d = g = 2$, and $\nusqueezed = 0.4480(3)$ for $d = g = 3$.
The other new result is the exponents for walks squeezed in a tube $(d,g) = (3,2)$ where we report $\nusqueezed = 0.3850(5)$ and $\nuunconf = 0.758(2)$.
These estimates are averages for the values obtained for $y \leq 0.5$, to avoid the effect of the critical region which is more significant in some models.
This could be due to more significant corrections to scaling or other systematic effects that are more significant for walks squeezed in a tube compared to other models, but certainly the value of $\nusqueezed$ settles for small $y$.
In order to be consistent we have reanalysed the data reported in Ref.~\cite{Bradly2026} for $(d,g) = (2,1)$ and $(d,g) = (3,1)$ in the same way as the other models.
All estimates for the squeezed phase exponents are summarised in table \ref{tab:Exponents}.

We reemphasise that for large squeezing force $y \to 0$ the value of $\nusqueezed$ does not approach any of the values expected for models equivalent to $y = 0$.
In particular, for walks squeezed by a box, $g = d$, $1/d < \nusqueezed^{(d,d)} < \nudim{d}$, where $1/d$ is the exponent for dense walks (the Hamiltonian path limit).
For the models with unconfined dimensions, $g < d$, $\nuunconf$ is strictly between the free walk values for different dimension, namely $\nudim{d} < \nuunconf^{(d,1)} < \nudim{d-1}$ for $g = 1$.
Similarly, for walks squeezed in a tube, $(d,g) = (3,2)$, $\nudim{3} < \nuunconf^{(3,2)} < \nudim{1}$.
The squeezed phase is distinct from simply reducing the dimension or the limit of dense walks.

\begin{table}
	\caption{
		Scaling exponents for squeezed self-avoiding walks. 
		We report numerical estimates for $\nusqueezed$ and $\nuunconf$ in the squeezed phase ($F > 0$ or $y < 1$).
		Estimates for walks squeezed by walls $g = 1$ are from data reported in \cite{Bradly2025}. 
		}
	\label{tab:Exponents}
	\begin{tabular}{|lcc|l|l|}
		\hline
		\multicolumn{3}{|c|}{Model} &  &  \\
		\hline
		$(d,g)$	& constraint & lattice	& \multicolumn{1}{c|}{$\nusqueezed$} & \multicolumn{1}{c|}{$\nuunconf$} \\
		\hline
		$(2,2)$ & box & squ 	& $0.581(1)$  	&  -- \\
		$(3,3)$ & box & sc 		& $0.4480(3)$  	& -- \\
		\hline
		$(3,2)$ & tube & sc 	& $0.3850(5)$  	& $0.758(2)$ \\
		\hline
		$(2,1)$ & walls & squ	& $0.433(1)$  & $0.874(4)$ \\
		$(3,1)$ & walls & sc 	& $0.3857(1)$  & $0.6454(8)$ \\
		\hline
	\end{tabular}
\end{table}

In \fref{fig:OrderParameterScaling} we have also shown the value $\nudim{d} / (1 + \nudim{d})$ (gray dashed line for $y < 1$), which appears quite close to the numerical estimates from Monte Carlo for models where $g < d$.
In particular, the values $\nudim{d} / (1 + \nudim{d})$, which are $3/7 \approx 0.43$ for $d = 2$ and $\approx\!0.37$ for $d = 3$.
This proposed value is \emph{speculatively} based on scaling arguments that we have considered previously that are underpinned by the proposed (albeit strictly unproven) link between SAWs and SLE \cite{Lawler2004}.
Specifically, for SAWs on the square lattice squeezed by parallel walls ($g = 1$), the walks can be considered to have two scaling regimes that can be married together \cite{Beaton2015b}. 
On a small scale, a segment of the walk that crosses between the two walls behaves like a free SAW, so it has $l^{1 / \nudim{2}}$ steps.
On the larger scale, each of these segments can be considered as one of $K$ steps in a quasi-1D walk confined by the parallel walls, so in total $n = K \, l^{1 / \nudim{2}}$.
Then in the limit that the separation between walls is small, one can obtain that the leading order exponent of $\avgL$ is $\nusqueezed = \nudim{2} / (1 + \nudim{2}) = 4/7$ for two-dimensional SAWs squeezed between two parallel plates.
Monte Carlo estimates of this exponent are in very good agreement with this proposed value \cite{Bradly2025}, as can be seen in \fref{fig:OrderParameterScaling}(a).
Although the SLE argument behind these values can only really be applied to $(d,g) = (2,1)$, the equivalent value $\nudim{3} / (1 + \nudim{3}) \approx 0.370$ is close to our numerical estimates for the two other $g < d$ cases on the simple cubic lattice, \fref{fig:OrderParameterScaling}(c,d).
The slight discrepancy is to be expected for the case where squeezing walks between two parallel plates does not induce quasi-1D behaviour.
However, for the $(d,g) = (3,2)$ case considered here where SAWs are squeezed in a tube, although SLE arguments do not apply, it is reasonable to speculate that for large force and long lengths the walks will have quasi-1D behaviour on the scale of the entire walk.
Furthermore, as discussed in Ref.~\cite{Bradly2025}, a corollary to the scaling argument suggests $\nuunconf = 2\nusqueezed$ in the squeezed phase, since the squeezing makes the walks similar to directed walks, whose endpoint height orthogonal to the main direction is a simple random walk.
We note that for small $y$ this seems to be a good estimate for $(d,g) = (2,1)$, i.e.~$\nuunconf = 6/7$ matches the numerical estimate in \fref{fig:OrderParameterScaling}(a) for walks on the square lattice squeezed by parallel walls.
It is not a good estimate for the $(d,g) = (3,1)$ case, where $\nuunconf \neq 2 \nusqueezed \approx 0.740$; this is expected as the quasi-1D picture does not hold here.
Interestingly however, this value does appear to be a good estimate for $\nuunconf$ for walks on the simple cubic lattice $(d,g) = (3,2)$, \fref{fig:OrderParameterScaling}(d), where the quasi-1D picture is intuitively more plausible.

\subsection{Metric quantities of SAWs squeezed in a tube}

\begin{figure}[t!]
	\centering
	\includegraphics[width=0.5\textwidth]{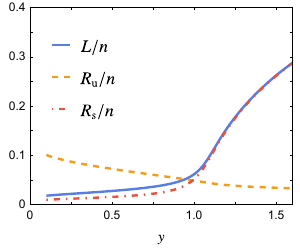}
	\caption{
		Metric quantities $\avgRunconf$ and $\avgRsqueezed$ compared against the order parameter $\avgL$ for SAWs on the simple cubic lattice squeezed by a tube, $(d,g) = (3,2)$. Data is shown only for $n = 1024$.
	}
	\label{fig:MetricTube}
\end{figure}

In the case of walks on the simple cubic lattice with force applied to a tube $(d,g) = (3,2)$, we show in \fref{fig:MetricTube} the metric quantities $\avgL$, $\avgRunconf$ and also the complement $\avgRsqueezed$.
All curves are for length $n = 1024$.
The two quantities $\avgL$ and $\avgRsqueezed$ are identical in the stretched phase where the endpoint typically lies on or very near the bounding tube.
In the squeezed phase $\avgRsqueezed$ is strictly less than $\avgL$ but we expect the same scaling, just with a smaller leading order coefficient.
The same behaviour is observed for the other cases, notably $g = d$.
We interpret this behaviour as a good sign for the quality of the simulation since it indicates that the endpoint is not `attracted' to the bounding box in the squeezed phase.
Since flatPERM samples walks by growing the free endpoint, there is a concern that during the simulation the free endpoint would spend most of the time near the bounding box and not explore the space of where the walk is both compact (the likely configuration in the squeezed phase) while also the free endpoint is in the interior.
This is due to the fact that we are not sampling dense walks, despite the large squeezing force.
On the other hand $\avgRunconf$ behaves the other way; it is smallest in the stretched phase where the end point is pulled away from the origin in a plane parallel to the surface.
In the squeezed phase it increases as the walk is forced into a narrow tube.
Interestingly, $\avgRunconf$ depends only weakly on the magnitude of the force, we do not see behaviour reminiscent of the escape transition in similar models \cite{Rensburg2023}. 
We attribute this to the fact that in those models there is a large difference in entropy between the tube and the bulk to which the walk `escapes', which is not present here since our tube is (semi-)infinite.

\subsection{Scaling at the critical point}

Finally, we verify that the transition is continuous in all cases considered here, as is expected for SAW models subject to a force, with the usual critical exponents \cite{Bradly2023}.
In the thermodynamic limit standard critical scaling theory holds that the singular part of the free energy behaves as a power law $f \sim |F - F_c|^{2-\alpha}$ as $F \to F_c$ for some critical exponent $\alpha$ and the correlation length diverges as $\xi \sim |F - F_c|^{-\nu}$.
For the models considered here $F_c = 0$ and the because the walks are free at zero force the exponent $\nu$ is the usual metric exponent $\nudim{d}$.
For finite size systems (i.e.~finite length $n$), the asymptotic behaviour of observables depend on universal scaling functions that are only a function of the ratio $n/\xi$.
In particular, the `specific heat' of our models is $\var(l) / n = \partial^2 f / \partial F^2$ and so altogether at the critical point $\var(l) / n \sim n^{2\nudim{d} - 1}$ or equivalently that $\alpha = 2 - 1/\nudim{d}$.
Namely, $\alpha = 2/3$ for $d = 2$ and $\alpha \approx 0.298$ for $d = 3$, indicating a continuous transition since $\alpha < 1$.
Typically, numerical estimates of this exponent would use the peak value of the variance (see \fref{fig:Thermo}(d,e,f)) as a proxy for the value at the critical point, but in our case we know the critical point exactly to be $F = 0$, or $y = 1$, and can estimate the scaling at this precise point.
For all models we obtain numerical estimates that are consistent with $\alpha = 2 - 1/\nudim{d}$, namely $\alpha = 0.6675(3)$ for $d = g = 2$, $\alpha = 0.303(3)$ for $d = g = 3$, and $\alpha = 0.314(1)$ for $(d,g) = (3,2)$.
Estimates for $(d,g) = (2,2)$ and $(3,3)$ were previously obtained in Ref.~\cite{Bradly2025}.
These estimates agree with the expected value from the scaling argument above.
Thus the transition is continuous in all models, and furthermore, the critical exponents depend \emph{only} on dimension of the lattice $d$ and independent of the number of dimensions $g$ in which the force is applied.

\section{Conclusion}
\label{sec:Conclusion}

We have investigated self-avoiding walks where an applied force acts on pairs of parallel walls in $g$ dimensions.
In all models we find standard ballistic scaling when the force stretches the walk, and standard free walk behaviour at the critical point of zero force.
Namely, the critical point is a continuous transition with critical exponents $\phi = \nudim{d}$ and $\alpha = 2 - 1/\nudim{d}$ where $\nudim{d}$ is the Flory metric exponent for SAWs in $d$ dimensions.
The scaling in the squeezed phase depends on the number of dimensions $g$ in which the force is applied, but in all models we find novel scaling exponents $\nusqueezed$ and $\nuunconf$ for the metric size parallel and perpendicular to the applied force, respectively.
In all models $\nusqueezed$ is independent of force while lying strictly between the free walk $y = 1$ value $\nudim{d}$ and the infinite force $y = 0$ value.
The latter is variously the value in $(d - 1)$ dimensions or the value for dense walks in a box value, depending on the model.
The complementary exponent is bounded by $\nudim{d} < \nuunconf < 1$.

However, while the squeezed phase scaling is novel in all models, we identify three cases.
First, when $g = d$, the walks are squeezed in a box and $\nusqueezed > 1/d$, i.e.~greater than the $y = 0$ or Hamiltonian walk limit. 
We have no argument for the value of the squeezed phase exponents.
Secondly, when $g = d - 1$ the walks are squeezed in a `tube'; for $d = 2$ there are arguments based on the connection between SAWs and SLE scaling that allows to treat the walks as quasi-1D and thus find $\nusqueezed \approx \nudim{d} / (1 + \nudim{d})$ and the corollary $\nuunconf = 2\nusqueezed$.
Somewhat surprisingly, our numerical estimates indicate that these values hold for the three-dimensional tube as well, namely $(d,g) = (3,2)$.
This suggests that the quasi-1D picture is valid.
Thirdly, the case $(d,g) = (3,1)$ which is similar to the previous in that $\nusqueezed \approx \nudim{d} / (1 + \nudim{d})$ is a good approximation, but there is no relation to SLE arguments and no intuitive quasi-1D behaviour.
Consequently, this case differs from the second in that $\nuunconf \neq 2 \nusqueezed$. 

An interesting future direction that could resolve some of the distinctions between these cases would be to consider higher dimensions.
For $d \geq 4$ the metric exponent takes on the mean-field value $\nudim{d} = 1/2$ and thus we would expect $\nusqueezed = 1/3$ for $g = 1$.
For $d = 4$ this may be difficult to confirm with Monte Carlo estimates due to logarithmic corrections that are typically present, but for $d \geq 5$ it should be clear.
Higher dimensions would also allow us to determine if there is different scaling amongst the `tube' cases where $1 < g < d$, for example $(d,g) = (4,2)$ and $(4,3)$ models.

Lastly, we remark on the geometry of the applied force.
In the case $g = d$ where the force is applied on all sides at the bounding box of the walks, we have assumed that the bounding box is square and aligned with the lattice.
One could also consider different bounding boxes, for example using the 1-norm (defining a bounding diamond on the square lattice or a bounding octahedron on the simple cubic lattice) or even more complicated shapes such as a bounding octagon on the square lattice.
We ran additional simulations where we measured the smallest bounding 1-norm ball for the square and simple cubic lattices and found very little difference to the results for a bounding square presented above, except for a factor of $\sqrt{d}$ when comparing the end-to-end distance $R$ with the average 1-norm `radius'.
In particular, the scaling exponents are identical (within error bars).
We conclude that the novel scaling found for the squeezed phase is not an artifact of the way the force is applied via a particular geometric constraint.

\acknowledgements			
The authors acknowledge financial support from the Australian Research Council via its Discovery Projects scheme (DP230100674).
This work was performed on the OzSTAR national facility at Swinburne University of Technology. The OzSTAR program receives funding in part from the Astronomy National Collaborative Research Infrastructure Strategy (NCRIS) allocation provided by the Australian Government, and from the Victorian Higher Education State Investment Fund (VHESIF) provided by the Victorian Government.
Data generated for this study is available on request.

\IfFileExists{../../../papers/bibtex/polymers_master.bib}
{\bibliography{../../../papers/bibtex/polymers_master.bib}}
{
	\bibliography{squeezed-saw.bib}
}

\end{document}